\documentclass[aip, preprint, jmp, english,showpacs,numerical,onecolumn]{revtex4-1}
\usepackage{float}
\usepackage{silence}
\usepackage[font=small,labelfont=bf]{caption}
\usepackage{amstext}
\usepackage{graphicx}
\usepackage{amsmath}
\usepackage{caption}
\usepackage{subcaption}
\usepackage[table]{xcolor}
\usepackage{colortbl}
\usepackage{siunitx}

\usepackage{silence}
 \usepackage{subfig}

\usepackage{graphics}
\usepackage{subfig}
\usepackage{babel}
\begin{document}

\title{The competition between Ohmic and drag based heating in laser-driven isochoric plasmas}
\author{R. A. B. Alraddadi}
\email{ralraddadi@ksu.edu.sa}
\affiliation{Department of Physics and Astronomy, College of Science, King Saud University,P.O. Box 2455, Riyadh 11451, Saudi Arabia}
\author{A. P. L. Robinson}
\affiliation{Central Laser Facility, STFC Rutherford-Appleton Laboratory, Didcot, OX11 0QX, United Kingdom}
\author{Raoul M G M Trines}
\affiliation{Central Laser Facility, STFC Rutherford-Appleton Laboratory, Didcot, OX11 0QX, United Kingdom}
\author{N. C. Woolsey}
\affiliation{York Plasma Institute, School of Physics, Engineering and Technology, University of York, York YO10 5DD, United Kingdom}
	
\begin{abstract}

Energy deposition using laser-driven fast (relativistic) electrons is an efficient and effective method for creating hot high-density plasmas at constant volume. The energy deposition process involves a complex interplay between Ohmic and drag-heating that determines the target electron temperature and temperate gradients. Here we present a computational study, using the hybrid particle-in-cell code ZEPHYROS to investigate the competition between drag and Ohmic heating. A reduced analytical model is provided to elucidate the results and to identify the general dependencies of Ohmic and drag-heating with ion density, laser intensity and pulse length. The results indicate that the two heating mechanisms are weakly dependent on the fast electron density with the strongest gradients resulting from Ohmic heating. Drag heating dominates in a target at greater depths, at higher density, and when using longer laser pulse lengths. This establishes the practicalities for guiding fast electron isochoric heating experiments.
\end{abstract}\maketitle

\section{Introduction}
\label{sec:one}

Laser-driven isochoric heating involves the use of intense short-pulse lasers to quickly increase electron temperature within a plasma. The timescales are sufficiently short that the ions remain cold and the plasma does not have time for hydrodynamic expansion. These are far-from-equilibrium hot \cite{sawada2024spatiotemporal,workman1995control} and warm dense matter (WDM)\cite{booth2015laboratory} plasmas that can be Fermi degenerate and strongly coupled. There is enormous interest within inertial confinement fusion\cite{key2006study,betti2016inertial} and high-energy-density laboratory astrophysics \cite{remington2006experimental,bulanov2015problems} in studying the properties of degenerate matter across a range of temperatures and densities. The high-intensity laser approach relies upon the efficient conversion of large fractions of laser energy into beams of energetic electrons, or via a secondary process into beams protons and other ions. These energetic particles deposit their energy into an adjacent target creating the plasma of interest. A key step is to understand the competing heating processes that lead to rapid isochoric formation of these high-density plasmas. For isochoric heating with fast electrons there are three main mechanisms that transfer energy from the energetic electron beam to a high-density plasma\cite{gus2022resistivity,norreys2014fast,robinson2014theory}; Ohmic (resistive), drag heating and thermal diffusion.\\

The order of these mechanisms is as follows \cite{glinsky1995regimes}; Ohmic heating can be achieved when the fast electron current, $\mathbf{j_f}$, is ponderomotively accelerated forward in the cold dense plasma. This sets-up electric fields that induce a return current density of background electrons, $\mathbf{j_c}$, under assumption of an approximate current balance \cite{bell1997fast}, i.e. $\mathbf{j_f}+\mathbf{j_c}\approx 0$. Since the latter has higher electron density ($n_c \gg n_f$), yet lower drift velocity $v_c$ than the fast electron current $v_f$, ($v_c \ll v_f$), these electrons are highly collisional. These collisions resistively heat the plasma to hundreds of eV. However, this heating cannot continue indefinitely as once the plasma enters the Spitzer regime, it becomes a good conductor and as the resistivity drops the temperature rise slows \cite{beg1997study}. This allows the fast electron beam to penetrate further and lose energy through collisions with background electrons. This process is known as drag heating. Thermal diffusion becomes important once a steep temperature gradient, for example between injection region and rear side of target, is established by Ohmic and drag heating. This diffusion is a slower process that carries the deposited energy towards the cooler regions of the target, this process is not consider.

This order of heating results in a strong longitudinal temperature gradient starting from the injection region, i.e. along the target.  Once the resistivity enters the Spitzer regime, Ohmic heating quickly reduces, fast electron beam penetration into a target is further obstructed by a number of mechanisms; electric field inhibition \cite{bell1997fast} limits the forward going fast electron current density and fast electron divergence \cite{green2008effect} causes transverse dispersion of the beam and transport instabilities \cite{weibel1959spontaneously,bret2005characterization}.
These instabilities lead to the radial break-up of the fast electron beams into filaments.
Transport inhibition and filamentation are undesirable as nonuniform deposition of energy causes transverse temperature gradients throughout a target. Isochoric heating via the fast electron heating is an attractive proposition but it is necessary to improve energy deposition to limit and reduce temperature gradients. This cannot be accomplished without a detailed understanding under which conditions Ohmic and drag heating operate.\\

Several studies have investigated the contributions of drag and Ohmic effects to fast-electron transport and energy deposition. The two mechanisms found to be comparable at sufficiently high current densities and the rapid plasma heating suppresses further growth of Ohmic heating \cite{vauzour2012relativistic,vauzour2014unraveling}. Also, it had found that the warm dense matter influences the balance between the two effects and higher resistivity enhances Ohmic heating \cite{vaisseau2015enhanced}. Volpe et al. \cite{volpe2013collisional} examined their influence on electron stopping power and penetration range, while Touati et al.\cite{touati2014reduced} demonstrated their dependence on background material properties. Santos et al. \cite{santos2017isochoric} examined their contributions to heating in thin multilayer targets. Although these studies established the importance of both mechanisms, a systematic quantitative assessment of how individual physical parameters independently affect drag and Ohmic heating, and the conditions under which either mechanism becomes dominant, remains limited. \\

In this work, using a three-dimensional hybrid particle-in-cell (PIC) code, ZEPHYROS\cite{robinson2014theory}, we investigate the interconnection and the spatial evolution of the two heating mechanisms under ideal conditions of heating a target. To clarify the role of the key physical parameters that alter competition between Ohmic and drag heating, a reduced analytical model is used to examine the results of the simulations. Together (the simulation and the model) indicate that Ohmic heating dominates at lower density whilst drag is the leading mechanism at and above solid density which is inline with Gus'kov et al.\cite{gus2022resistivity}. The competition between the two processes becomes complicated at solid density as Ohmic heating is initially the leading cause of heating but falls due to the electric field inhibition and transverse scattering \cite{bell1997fast,davies1997short}, drag heating becomes dominant. A further factor is the heating time; Ohmic heating occurs quickly, whereas in comparison drag heating occurs more slowly.\\

The structure of this paper is as follows: In Sec.  \ref{sec:simulation}, we present the simulation setup of the hybrid-PIC ZEPHYROS code. The results of competition between drag and Ohmic heating are given in Sec.\ref{sec:Sim_results}. Section \ref{sec:analytic} provides a simple analytical model used to interpret simulations results. Discussions and conclusions are drawn in Sec \ref{sec:conclusion}.

\section{SIMULATION Set-up}
\label{sec:simulation}

The simulations were performed using the three-dimensional hybrid-PIC code ZEPHYROS. A carbon target is used with $(x,y,z)$ dimensions of $300\times22\times22~\mathrm{\mu m^3}$ with reflective boundaries. The computational cells are cubes and 
$1 ~\mathrm{\mu m}$ in each direction. The focal spot size of the laser is cosine-squared function with a full-width-half-maximum radius $r_{spot}$ of $10 ~\mathrm{\mu m}$. The transverse absorption profile is determined by $I= \beta I_0 \cos^2{(\pi r/ 2r_{spot})}$, where $I_0$ is the peak laser irradiation intensity and $r$ is the radial distance from $ y = z =$ \SI{11}{\micro m}. This design ensures a robust comparison between the two heating mechanisms along the $300 ~\mathrm{\mu m}$ length of the target and prevents fast electron beam divergence. This laser-target has been tested with different fast electron injection divergence angles and no effect due to divergence was found. In addition, filamentation and the fast current density hollowing did not occur in the simulations. Fast electrons were injected from the $x=0$ plane, with the injection region centered on $ y = z =$ \SI{11}{\micro m}. The number of macroparticles injected per time step was roughly 270 000, which is 850 macroparticles per injection cell per time step and travel in the $+x$ direction.  The laser wavelength is $1 ~\mathrm{\mu m}$, typical of a Nd:glass system such as the Vulcan laser facility \cite{musgrave2015review}. We used a square injection profile. The initial target temperature is 1 eV. The fast electron energy is calculated based on Beg et al. \cite{beg1997study} (Beg’s scaling) at sub-relativistic intensities and Wilk et al.\cite{wilks1992absorption} ponderomotive  scaling (Wilk’s scaling) for relativistic intensities. The background resistivity model follows the Lee and More description \cite{lee1984electron}. This model is applicable across a wide range of densities and temperature and the electron-ion collision rate from Coulomb logarithm reflects the strong coupling and electron degeneracy effects. The Lee and More model evolves with the local plasma conditions, transitioning from the low-temperature regime toward classical Spitzer-like behavior when the background plasma reaches sufficiently high temperatures and ionization increases. The latter was calculated using the Thomas-Fermi model \cite{thomas1927calculation,enrico1927metodo}. A list of  simulation parameters are summarized in Table \ref{table:table1}. Run `A1' is the reference simulation which supports the discussion. This simulation uses a solid density carbon target and pulse duration 3 ps, peak intensity 10$^{19}$ W/cm$^{2}$ and a laser-to-fast electron conversion efficiency of 30$\%$ \cite{green2008effect}.\\

\begin{table}[ht]
\centering
\begin{tabular}{|c|c|c|c|c|c|}
\hline
Run & $n_i~(\mathrm{m^{-3}})$
    & $t_h~(\mathrm{ps})$
    & $I_L~(\mathrm{W/cm^{2}})$
    & $Z$ & $\beta~(\%)$ \\
\hline
\rowcolor{lightgray}
A1 & $10^{29}$ & 3 & $10^{19}$ & 6 & 30 \\
\rowcolor{white}
A2 & $10^{28}$ & & & & \\
A3 & $10^{30}$ & & & & \\
B1 & & 0.5 & & & \\
B2 & & 1   & & & \\
B3 & & 2   & & & \\
C1 & & & $10^{17}$ & & \\
C2 & & & $10^{18}$ & & \\
C3 & & & $10^{20}$ & & \\
D1 & & & & 13 & \\
D2 & & & & 22 & \\
D3 & & & & 29 & \\
E1 & & & & & 5  \\
E2 & & & & & 10 \\
E3 & & & & & 20 \\
\hline
\end{tabular}
\caption{Simulation parameters. Run A1 is the reference
simulation used throughout the discussion. Blank entries
indicate values identical to those of the reference
simulation.}
\label{table:table1}
\end{table}


\section{Simulation Results}
\label{sec:Sim_results}

We test the competition between heating mechanisms on ion density $n_i$, heating time $t_h$, laser intensity $I_L$, atomic number $Z$,and laser to fast electron energy conversion efficiency $\beta$. The aim is to demonstrate under which conditions a particular heating process is the leading process and how this governs the the background electron temperature and the temperature gradients in a target. The ratio of the time-integrated energy density of drag to Ohmic heating and temperature along the length of the target is presented through a series of figures.

\subsection{Scaling with ion density}

\begin{figure}[htbp]
    \centering

    \begin{subfigure}{0.48\textwidth}
        \centering
        \includegraphics[width=\linewidth]{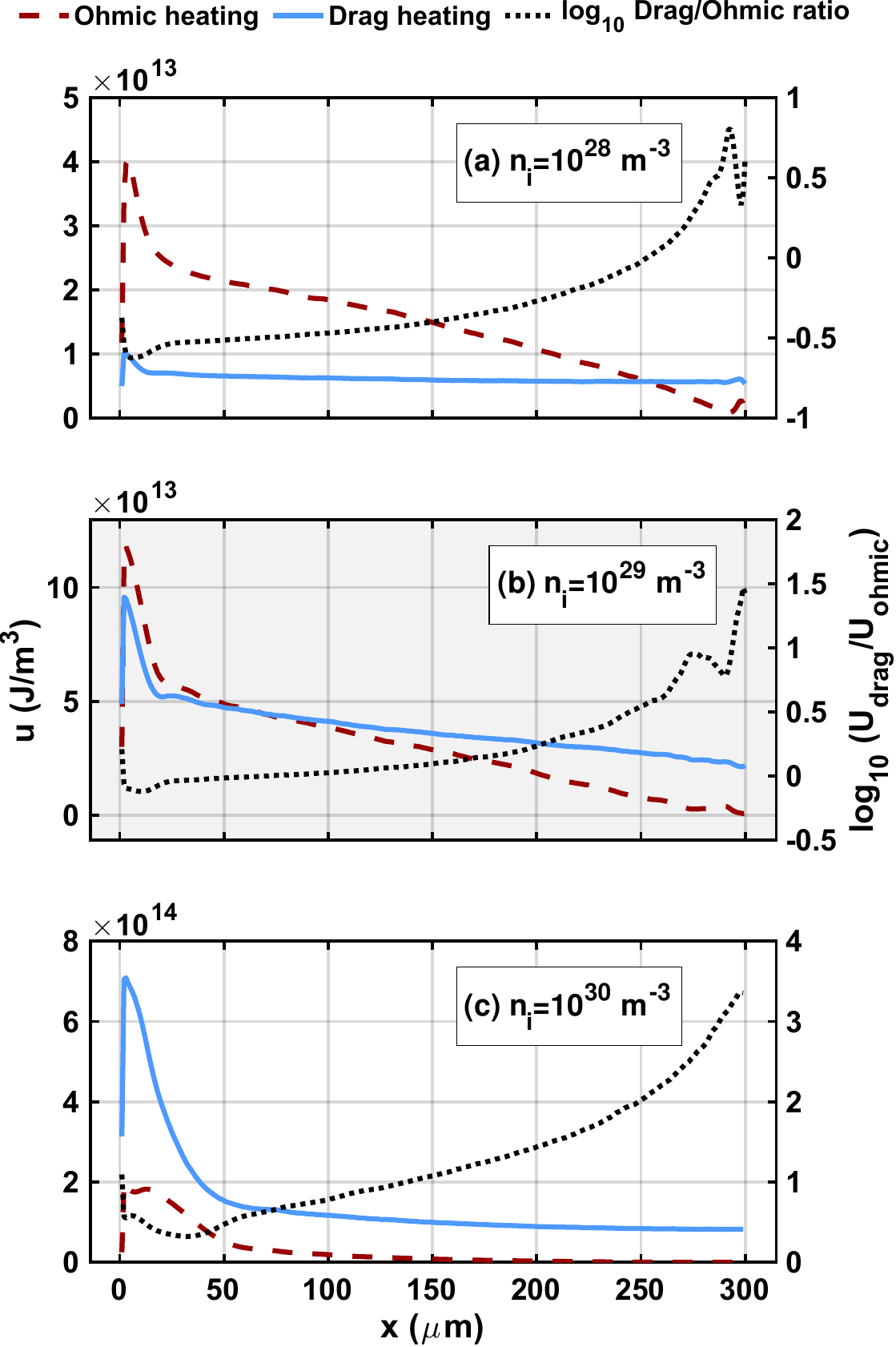}
    \end{subfigure}
    \hfill
    \begin{subfigure}{0.45\textwidth}
        \centering
        \includegraphics[width=\linewidth]{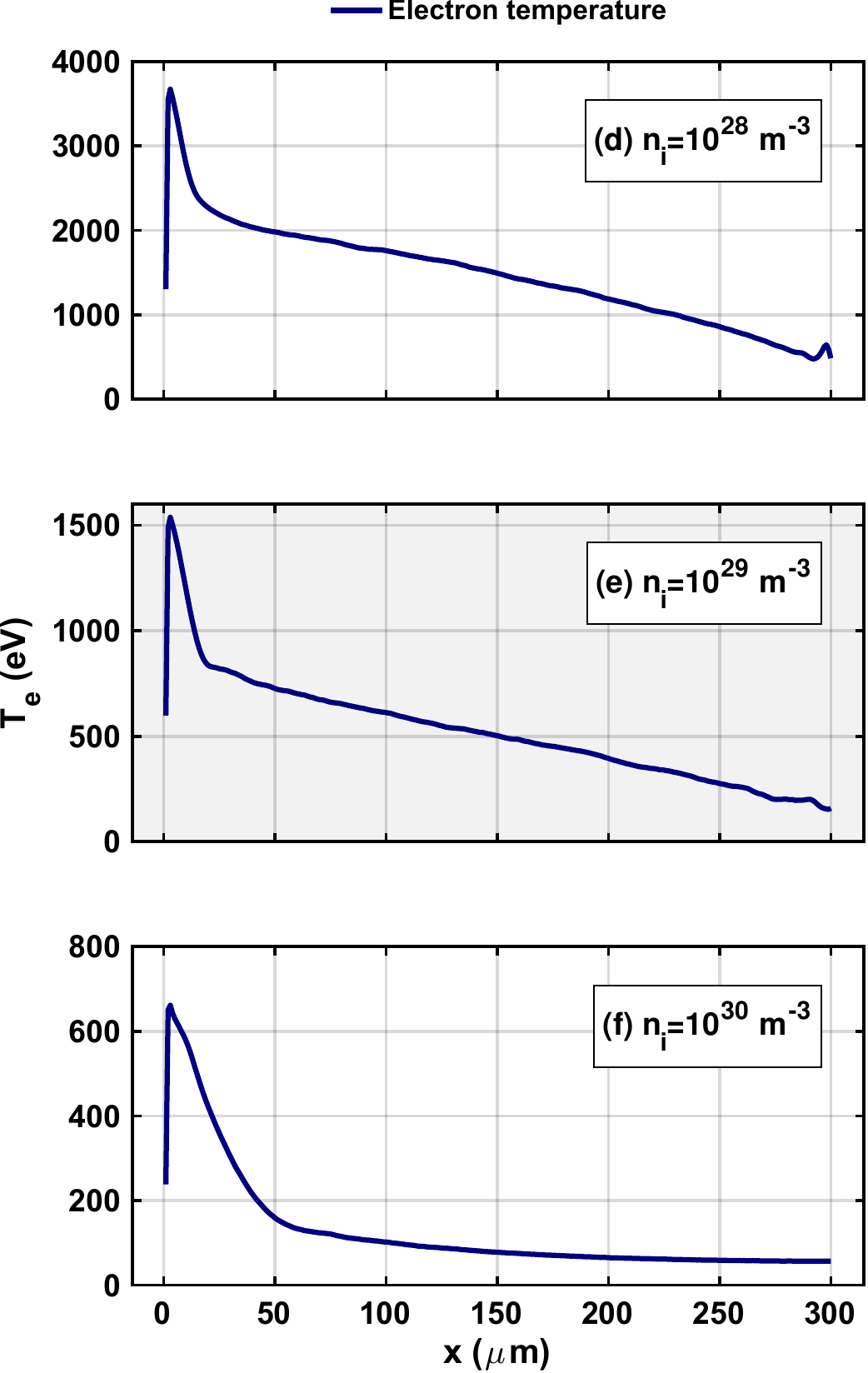}
    \end{subfigure}

    \caption{\label{fig:Figure1} In the left column (a)-(c): plots of time-integrated energy density, $u$ (J/m$^3$), as function of longitudinal distance, $x$. Ion densities is the key parameter in these plots, group's A in Table \ref{table:table1}; drag heating by hight blue-solid line, Ohmic heating is represented by red-dashed line and log$_{10}$ of their ratio by black dotted line. In the right column (d)-(f): line-out of electron temperature (eV) at $y=x=11~\mathrm{\mu m}$, i.e. in the middle of target. The resulting temperature is from both heating mechanisms. In all six plots the electrons are injected from left and the data are extracted at 5 ps.}
    \label{fig:transmission}
\end{figure}

A set of three simulations, defined by group A, were carried out to study the scaling with ion density. These used standard simulation set-up but the ion densities chosen were $n_i=10^{28},10^{29}$, and $10^{30}$ m$^{-3}$. The left column of Figure \ref{fig:Figure1} shows the resulting energy deposition due to Ohmic and drag processes and displayed as the time-integrated energy density as a function of longitudinal distance $x$ in the target. Notable among the three cases is the reference (solid density, $n_i=10^{29}$ m$^{-3}$) shown as the shaded graphs in Fig.\ref{fig:Figure1} (b) where at electron injection region ($x = 0$), there is strong heating with minimal difference between Ohmic and drag heating. This is due to the high fast electron density and high resistivity in this region. This (and all simulations) see a rapid drop in energy deposition in this region up to $x \sim 30~\mathrm{\mu m}$, this is due to electric field inhibition restricting the penetration of a high current density electron beam. A near parity between the heating mechanisms continues up to $x \approx 60~\mathrm{\mu m}$. Beyond this distance, the reduction in the fast electron current density, due to electric field inhibition and transverse scattering \cite{bell1997fast,davies1997short}, weakens Ohmic heating and drag heating. This results from fast electrons scattering with cooler electron populations as the target ionizes starts to dominate.\\

In the high density target, $n_i=10^{30}$ m$^{-3}$, Fig.\ref{fig:Figure1}(c), drag heating is the dominant heating mechanism throughout the target, and near to the injection region exceeds Ohmic heating by a factor of three. After $x \approx 50~\mathrm{\mu m}$, drag significantly rises with distance compared to Ohmic heating, indicating that most heating behind this region would be collisional drag with small Ohmic heating contribution. The opposite is observed in the low density target, $n_i=10^{28}$ m$^{-3}$, Fig.\ref{fig:Figure1} (a). Here Ohmic heating is dominant to $x \approx 250~\mathrm{\mu m}$ yet dropping at a steady gradient whilst drag heating remains near constant throughout the target and becomes dominant beyond $x \approx 250~\mathrm{\mu m}$. \\

The right column of Figure \ref{fig:Figure1}(d)-(f) shows the corresponding longitudinal electron temperature profiles for the three ion densities. The behavior of curves is in agreement with energy density data shown Figure \ref{fig:Figure1}(a)-(c). Whilst the energy deposition is maximal at high densities, higher temperatures are reached for lowest density targets. Thus, if high background temperatures are of interest it is advantageous to use a low density target. However, at low density Ohmic heating dominates and strong temperature gradients should be anticipated. \\

Ohmic heating is proportional to the square of the fast electron density \cite{norreys2014fast} which, due to the target geometry, remains constant beyond the region where electric field inhibition is prevalent (to $x \sim 50~\mathrm{\mu m}$). The decline in heating is due to decrease in resistivity, which in the Spitzer regime scales\cite{bell2003resistive,robinson2014theory} at $T^{-3/2}_e$ . In the reference case, Fig.\ref{fig:Figure1}(b), there is an interplay between the two heating mechanisms, reducing the temperature gradient, Fig.\ref{fig:Figure1}(e), along the target. In the high density target, Fig.\ref{fig:Figure1}(f), drag heating is prevalent and the temperature gradient beyond $x \sim 50~\mathrm{\mu m}$ is the shallowest of all the simulations. The temperatures are relatively low due to a higher heat capacity.\\

Our numerical study of the role of the ion densities indicates that Ohmic heating is dominant in low density targets while drag heating more important in compressed solid targets. A complex behavior of both mechanisms is expected in the case of a solid density target, yet this behavior is also controlled by the heating time which will be discussed in the next section.

\subsection{Scaling with heating time}

\begin{figure}[htbp]
    \centering

    \begin{subfigure}{0.48\textwidth}
        \centering
        \includegraphics[width=\linewidth]{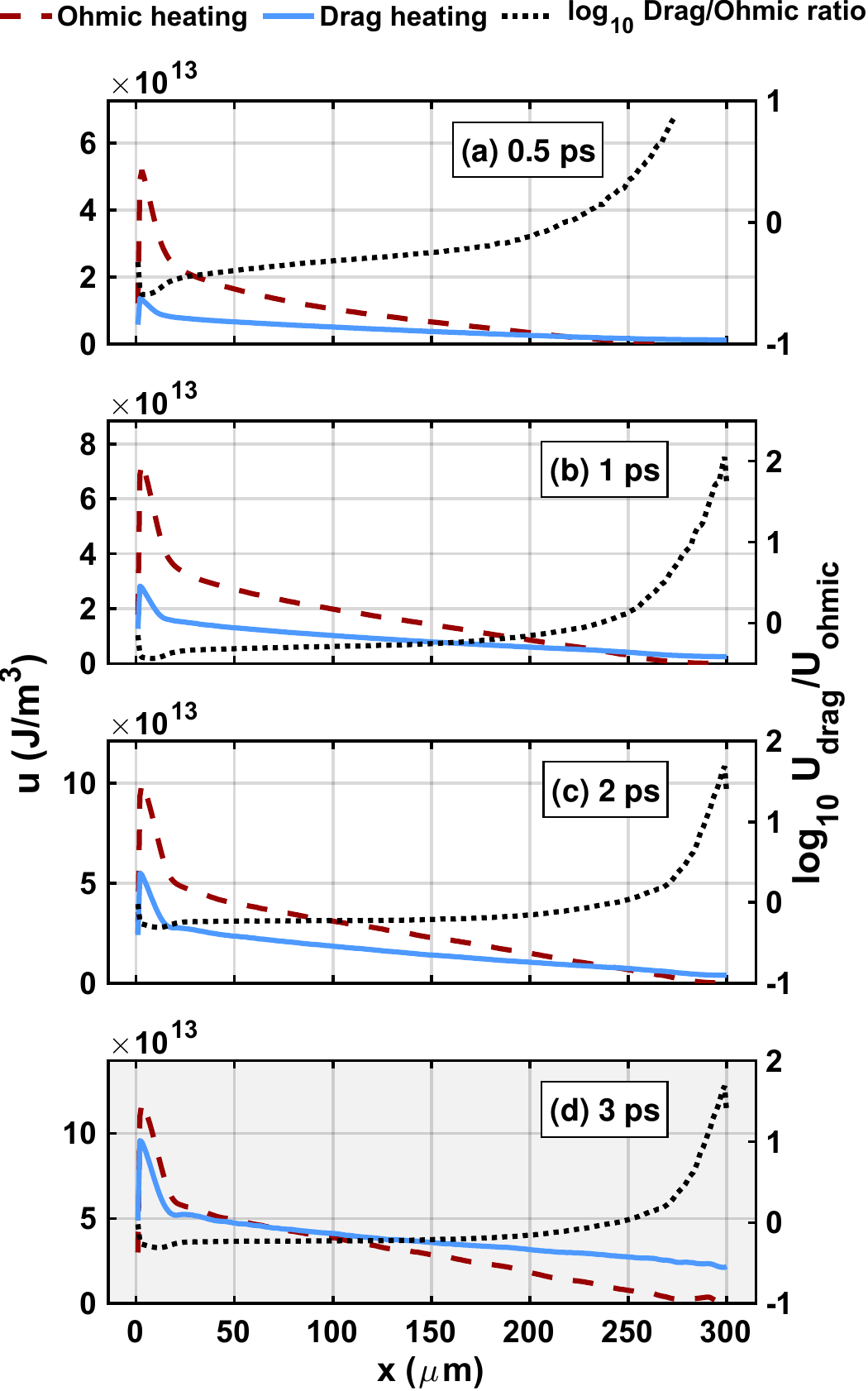}
    \end{subfigure}
    \hfill
    \begin{subfigure}{0.46\textwidth}
        \centering
        \includegraphics[width=\linewidth]{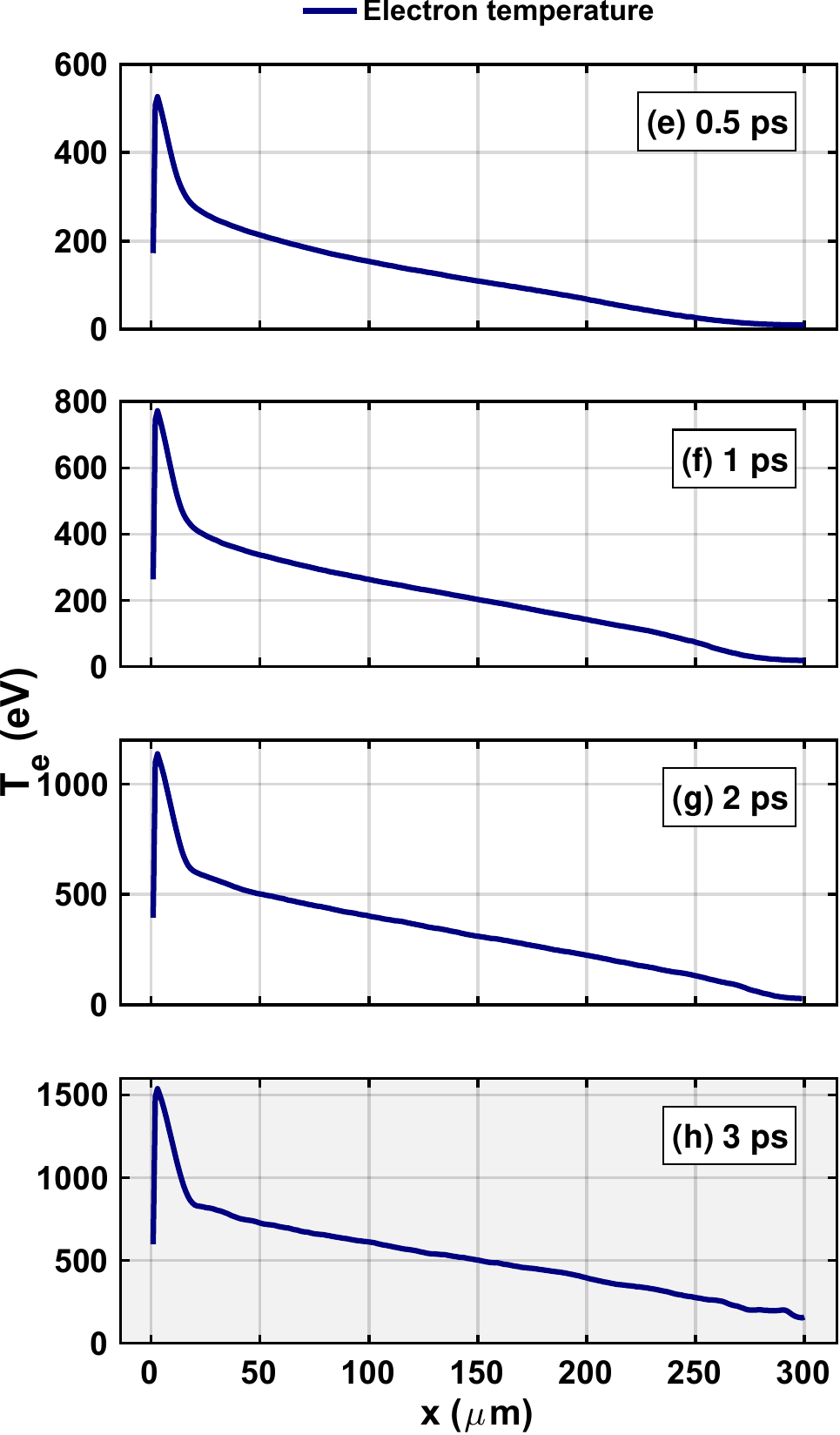}
    \end{subfigure}

    \caption{\label{fig:Figure2} In the left column (a)-(d): plots of time-integrated energy density, $u$ (J/m$^3$), as function of longitudinal distance, $x$. The heating time is tested in these plots, group's B in Table \ref{table:table1}. drag heating by hight blue-solid line, 
    Ohmic heating is represented by red-dashed line and log$_{10}$ of their ratio by black dotted line. In the right column (e)-(h): line-out of electron temperature (eV) at $y=x=11~\mathrm{\mu m}$, i.e. in the middle of target. The resulting temperature is from both heating mechanisms. In all six plots the electrons are injected from left and the data are extracted after a period of the end of the heating pulse.}
    \label{fig:transmission}
\end{figure}

A set of three simulations were carried out to test heating time scaling, group B. This set will be compared to run A1 ($t_h$= 3 ps) as the only difference is in electron injection. The heating times were $t_h= 0.5, 1,$ and 2 ps. Figures \ref{fig:Figure2}(a)-(c) show Ohmic heating is dominant up to and beyond $x \sim 200~\mu m$. Ohmic heating increases with pulse length, and doubles when comparing a pulse duration of 0.5 ps to 1 ps. Ohmic heating increases for 2 ps pulse but by a lower factor. The reduction in the Ohmic-to-drag heating ratio is predominantly driven by an increase in drag heating with increasing pulse length. It is apparent from Figures \ref{fig:Figure2}(a)-(c) that Ohmic heating is effective for  shorter pulse durations, as effective Ohmic heating requires higher resistivity. Indeed, the use of 3 ps of electron injection, Figs.\ref{fig:Figure1}(b) and (e), illustrates the importance of drag heating as the pulse length increases. 

\subsection{Laser intensity effect}

\begin{figure}[htbp]
    \centering

    \begin{subfigure}{0.48\textwidth}
        \centering
        \includegraphics[width=\linewidth]{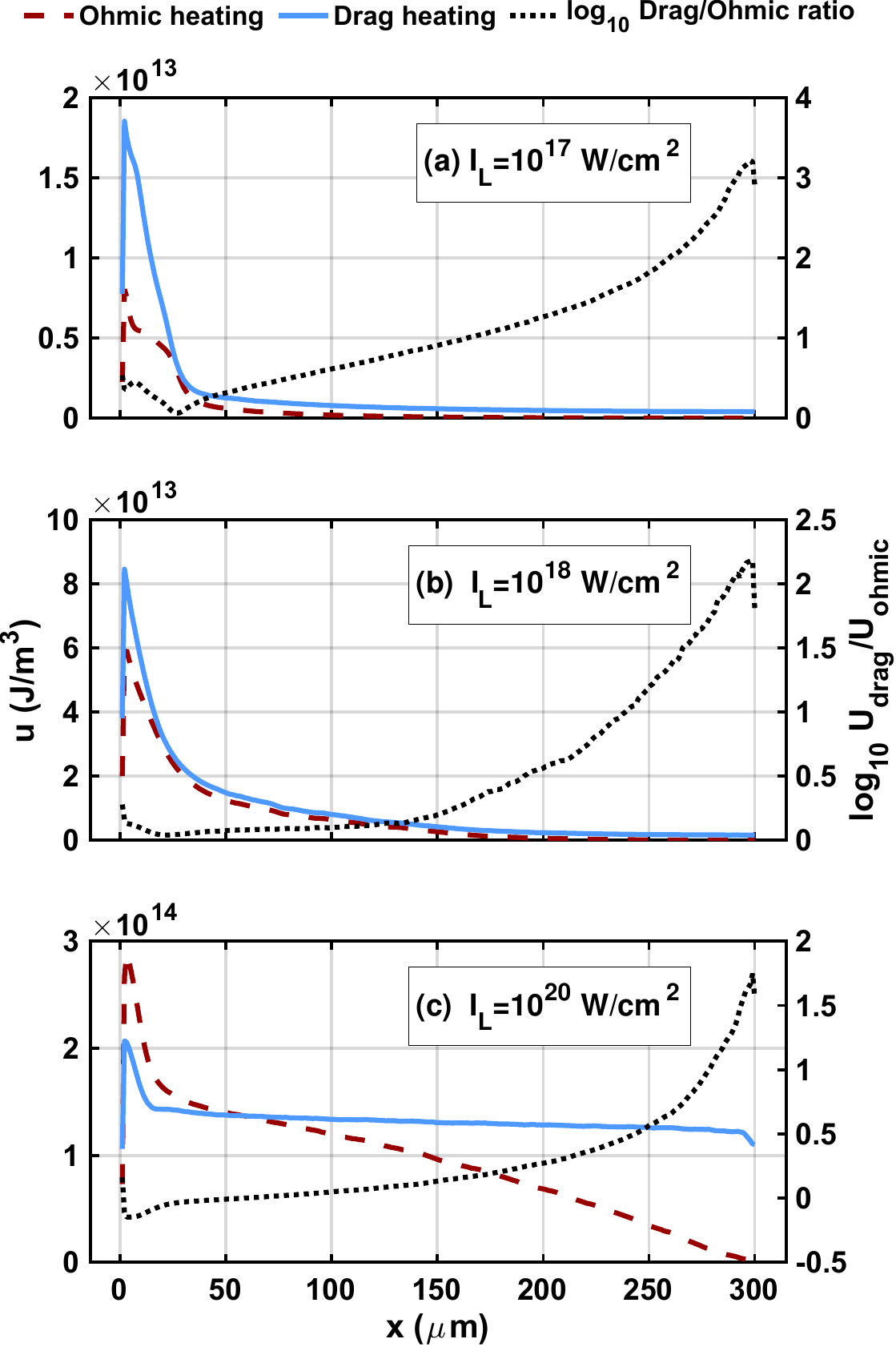}
    \end{subfigure}
    \hfill
    \begin{subfigure}{0.455\textwidth}
        \centering
        \includegraphics[width=\linewidth]{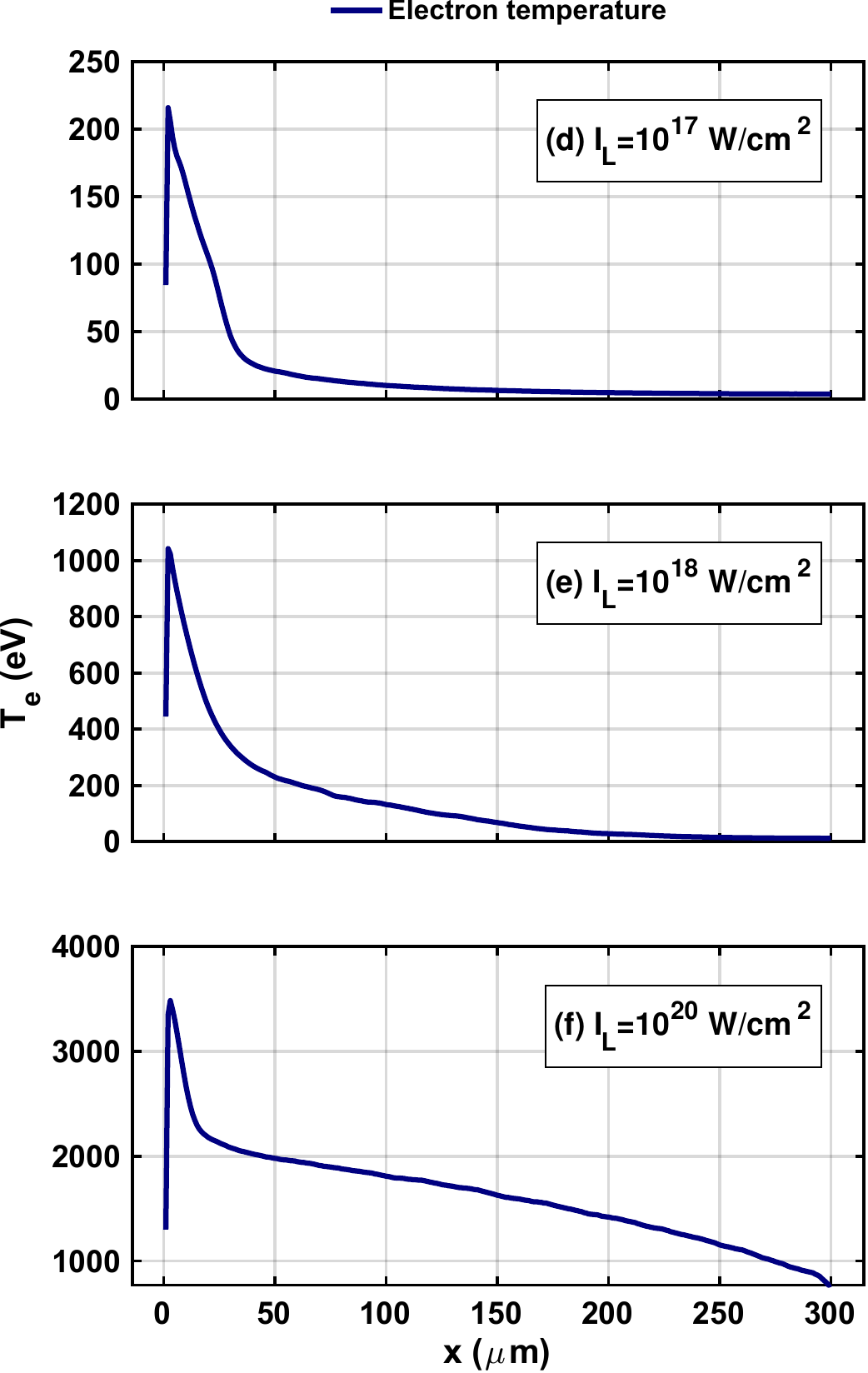}
    \end{subfigure}

    \caption{\label{fig:Figure3} In the left column (a)-(c): plot of time-integrated energy density, $u$ in (J/m$^3$), as function of longitudinal distance, $x$. The laser intensity is tested in these plots, group's C in Table \ref{table:table1}. drag heating by hight blue-solid line, 
    Ohmic heating is represented by red-dashed line and log$_{10}$ of their ratio by black dotted line. In the right column (d)-(f): line-out of electron temperature (eV) at $y=x=11~\mathrm{\mu m}$, i.e. in the middle of target. The resulting temperature is from both heating mechanisms. In all six plots the electrons are injected from left and the data are extracted at 5 ps.}
\end{figure}

In the reference simulation, the laser intensity was $I_L=10^{19}$ W/cm$^{2}$ which for a $1 ~\mathrm{\mu m}$ laser results in the generation of a relativistic fast electron beam. The extent to which laser intensity governs the heating mechanisms is explored through a series of simulations using Beg’s scaling for $I_L=10^{17}$ W/cm$^{2}$ and on Wilk’s scaling for $I_L= 10^{18}$, and $10^{20}$ W/cm$^{2}$. \\

Again, the left column in Figure \ref{fig:Figure3}(a)-(c) shows the behavior of the two processes as a function of longitudinal distance of the target. Here the ion density is fixed at solid density. These figures illustrate that laser intensity determines the injected electron temperature which then governs the competition between Ohmic and drag heating along the target. At a sub-relativistic intensity, 10$^{17}$ W/cm$^2$, Fig. \ref{fig:Figure3}(a), drag heating is higher than Ohmic means by a factor exceeding two near the laser-interaction and electron injection region. From $x \approx 25~\mathrm{\mu m}$ to the end of target length, drag heating increases gradually. \\

In the moderately relativistic regime, $10^{18}$ W/cm$^2$, Fig.\ref{fig:Figure3}(b), drag heating is slightly higher than Ohmic near the interaction region up to $\approx 15~\mathrm{\mu m}$ then the difference is small whilst beyond $\approx 150~\mathrm{\mu m}$, drag heating increases.\\

For relativistic laser intensities, Fig. \ref{fig:Figure1}(b), and $10^{20}$ W/cm$^2$, Fig. \ref{fig:Figure3}(c) Ohmic heat dominates at the interaction region and drag drives most of the target heating after $x \approx 60~\mathrm{\mu m}$. This competition is much more pronounced at $10^{20}$ W/cm$^2$, with a more rapid drop in Ohmic heating at $10^{20}$W/cm$^2$ compared to that of $10^{19}$W/cm$^2$. In addition, after the initial $\approx 15~\mathrm{\mu m}$, drag heating along the target is observed to be near constant for the $10^{20}$ W/cm$^2$ simulation (Fig. \ref{fig:Figure3}(c)) whilst there is a gradual decline at $10^{19}$ W/cm$^2$ (Fig. \ref{fig:Figure1}(b)).\\

The difference in heating processes with laser intensity stems from the fast electron energy scaling with laser intensity at $I_L^{1/3}$ for a sub-relativistic beam and $I_L^{1/2}$ for a relativistic beam. The link between the laser intensity with both heating in term of fast electron energy is discussed in Sec. \ref{sec:analytic}.\\ 

The target temperature, the right column of Fig.\ref{fig:Figure3}(d)-(e), shows significant increases in temperature with increasing laser intensity. At sub-relativistic intensity, the drop in temperature with distance is significant with only the first $\approx 50~\mu m$ of the target heated to a notable temperature. At relativistic intensities, the temperature gradients are steep yet heating occurs to large target depths.\\ 

Overall, when generating electron beam at sub-relativistic intensity the drag is strong and can heat a narrow region close to the laser-interaction to modest electron temperature. Ohmic heating starts to out-compete drag heating as electron energy increases and becomes relativistic, this however is limited to a region close to the laser interaction. Beyond this region drag heating becomes more important. There is a clear dependence with temperature rising with the increase in the laser intensity as the amount of energy delivered to a target increases.

\subsection{Atomic number $Z$}

\begin{figure}[htbp]
    \centering

    \begin{subfigure}{0.48\textwidth}
        \centering
        \includegraphics[width=\linewidth]{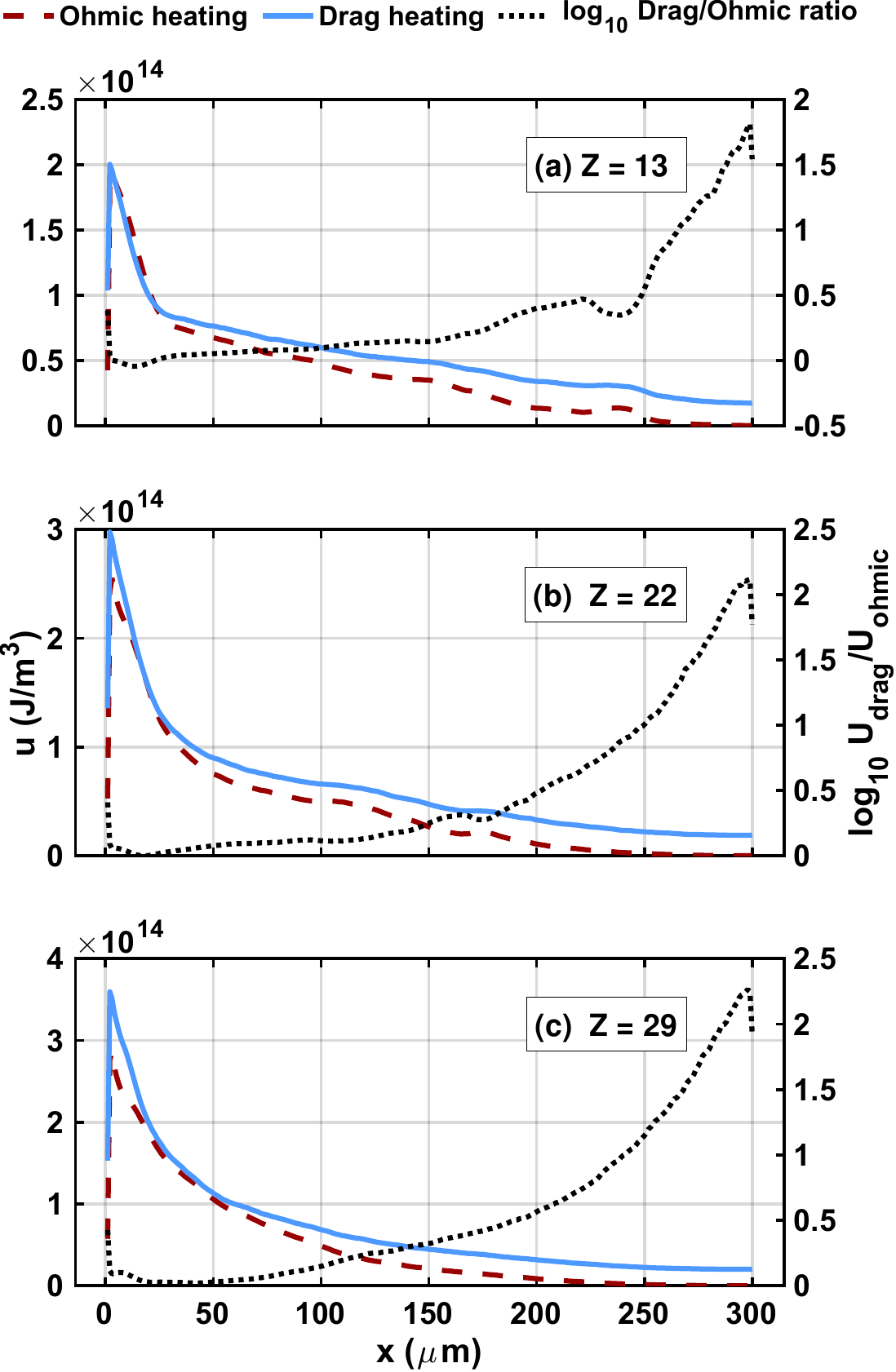}
    \end{subfigure}
    \hfill
    \begin{subfigure}{0.455\textwidth}
        \centering
        \includegraphics[width=\linewidth]{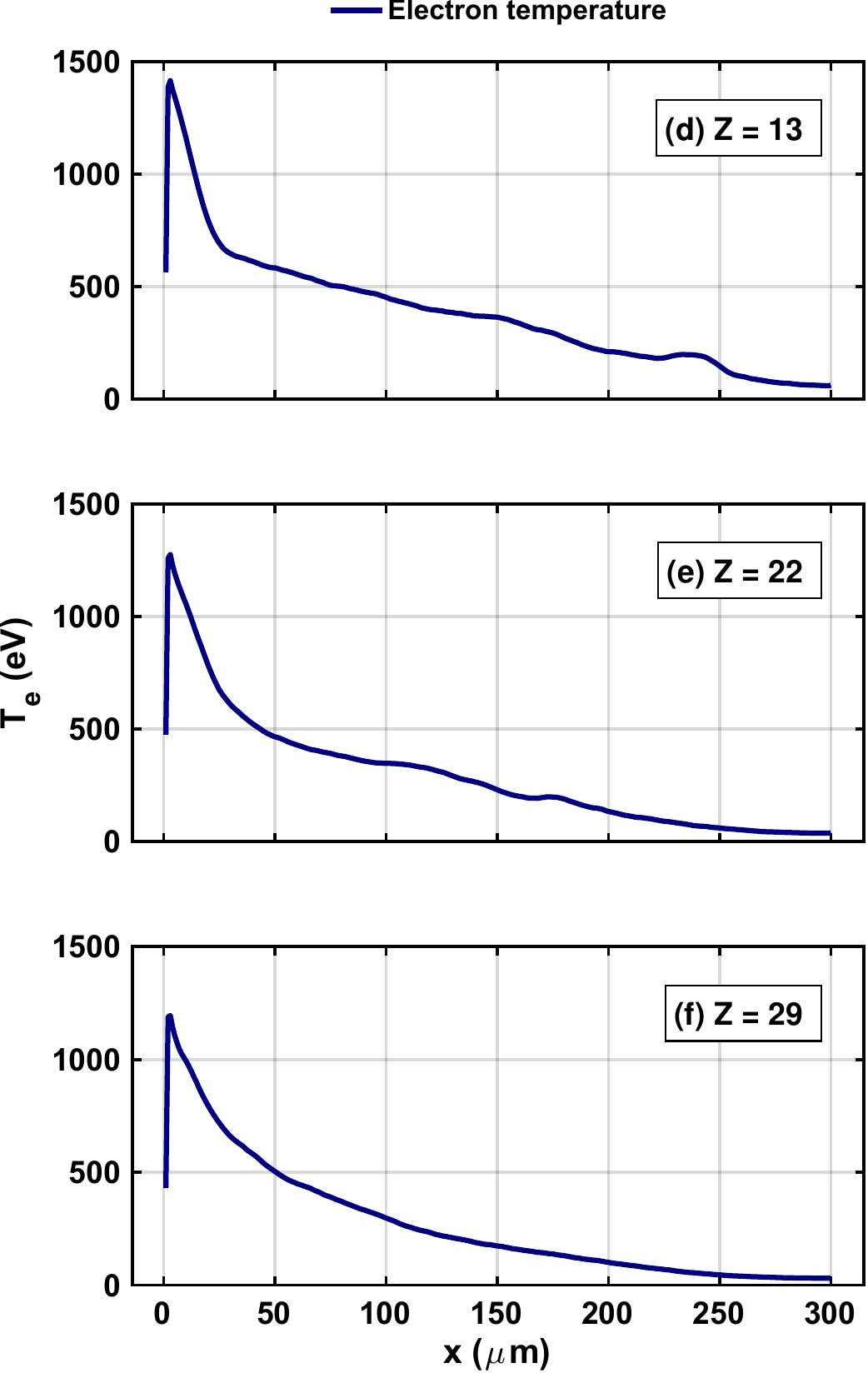}
    \end{subfigure}

    \caption{\label{fig:Figure4} In the left column (a)-(c): plots of time-integrated energy density, $u$ (J/m$^3$), as function of longitudinal distance, $x$. The Z-number with fixed ion density $10^{29} m^{-3}$ is tested here, group's D in Table \ref{table:table1}; drag heating by hight blue-solid line, Ohmic heating is represented by red-dashed line and log$_{10}$ of their ratio by black dotted line. In the right column (d)-(f): line-out of electron temperature (eV) at $y=x=11~\mathrm{\mu m}$, i.e. in the middle of target. The resulting temperature is from both heating mechanisms. In all six plots the electrons are injected from left and the data are extracted at 5 ps.}
\end{figure}

In the reference simulation, the target was carbon ($Z = 6$) with ion density of $10^{29}$ m$^{-3}$. This is compared at fixed the ion density, $10^{29}$ m$^{-3}$, with simulations using $Z= 13$ (aluminum), 22 (titanium) and 29 (copper). For an actual solid-density properties, the reader is referred to the work of Chawla et al. \cite{chawla2019effect}.\\

These simulations are shown as group D in Table \ref{table:table1} and in Figures \ref{fig:Figure4}(a)-(f). All the simulations have the same ion densities, whilst the electron density depends upon $Z^*$, plasmas with higher atomic number will have higher electron density due to the ionization potential associated with sequential ionization. We found the behavior of both heating mechanisms are similar for all the three materials. This indicates that there is a weak effect of atomic number $Z$ on competition of Ohmic and drag processes. There are differences in drag heating that arises through increases in electron density during the target ionization.  At low $Z$ such as the reference simulation where $Z=6$, Ohmic heating is lower compared to higher atomic number materials shown in Fig.\ref{fig:Figure4}(a)-(c). This $Z$ dependent increase in electron density number does not affect the electron temperature as shown in Fig.\ref{fig:Figure4} (d)-(f). This shows that atomic number $Z$ has negligible role in target heating under these conditions.

\subsection{Absorption coefficient effect}

\begin{figure}[htbp]
    \centering

    \begin{subfigure}{0.48\textwidth}
        \centering
        \includegraphics[width=\linewidth]{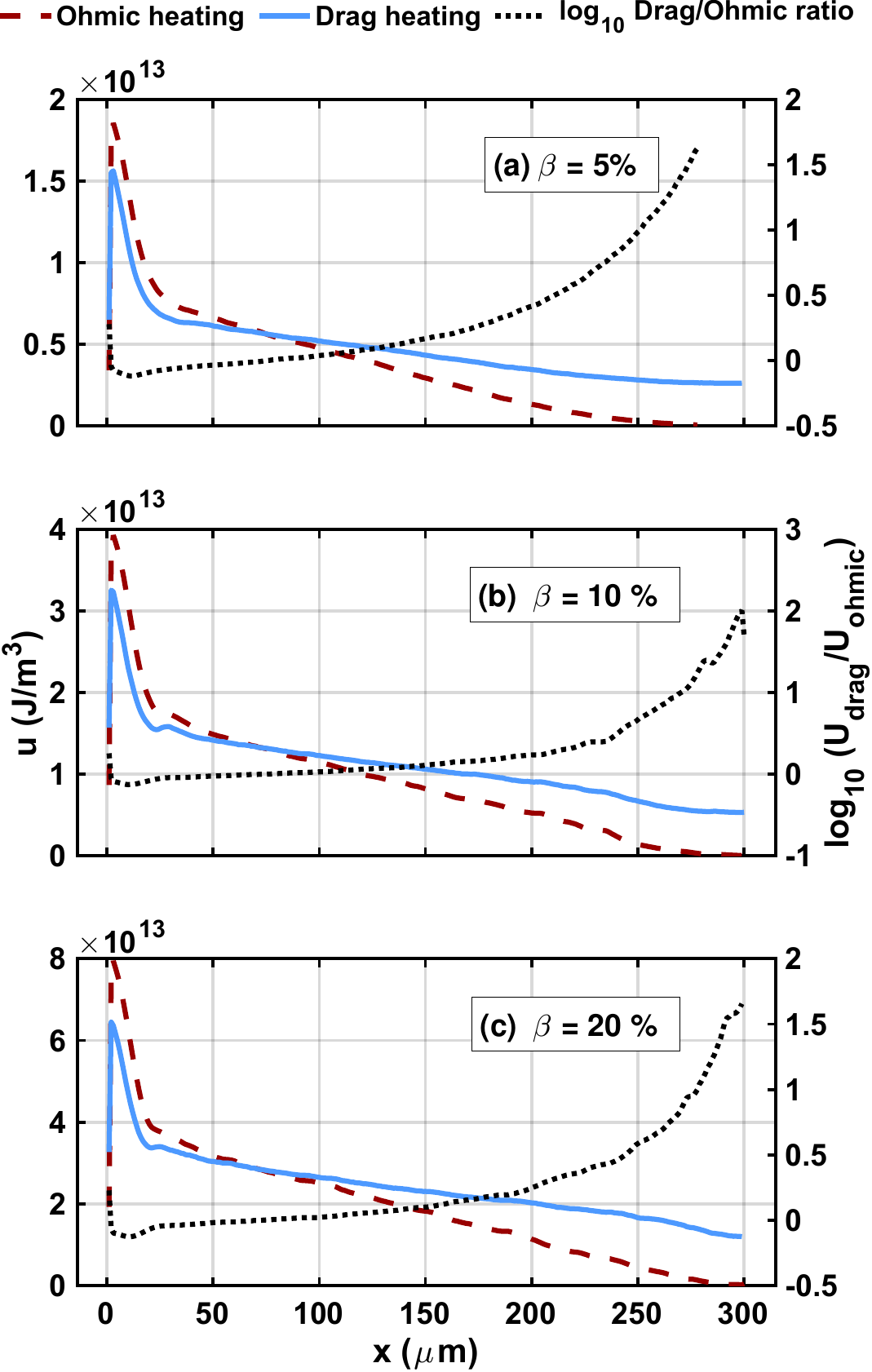}
    \end{subfigure}
    \hfill
    \begin{subfigure}{0.455\textwidth}
        \centering
        \includegraphics[width=\linewidth]{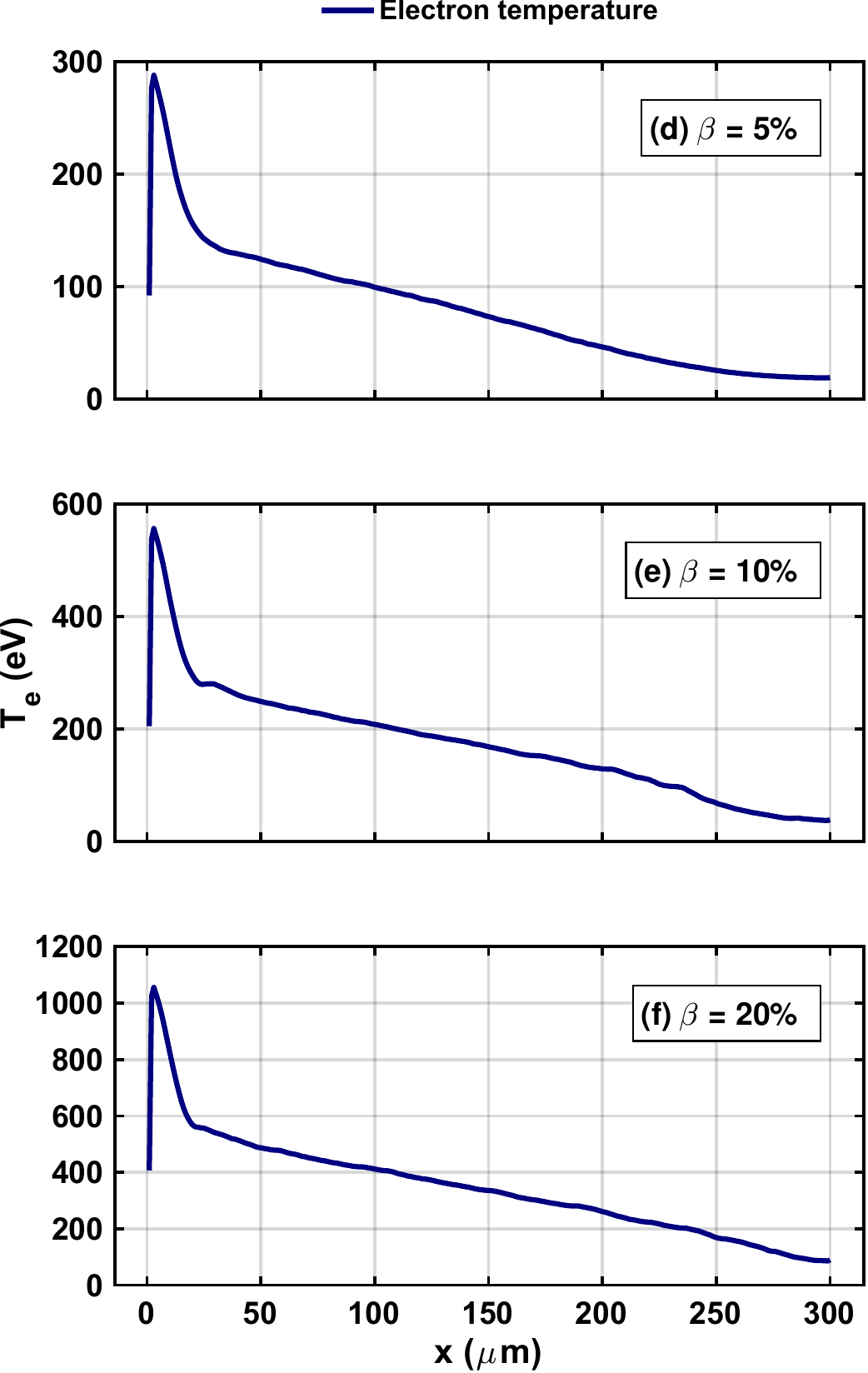}
    \end{subfigure}

    \caption{\label{fig:Figure5} In the left column (a)-(c): plot of time-integrated energy density, $u$ in (J/m$^3$), as function of longitudinal distance, $x$. The absorption coefficient is tested, group's E in Table \ref{table:table1}; drag heating by hight blue-solid line, Ohmic heating is represented by red-dashed line and log$_{10}$ of their ratio by black dotted line. In the right column (d)-(f): line-out of electron temperature (eV) at $y=x=11~\mathrm{\mu m}$, i.e. in the middle of target. The resulting temperature is from both heating mechanisms. In all six plots the electrons are injected from left and the data are extracted at 5 ps.}
\end{figure}

The competition is unaffected by reducing the absorption coefficient $\beta$ as seen in Figure \ref{fig:Figure5}(a)-(c) and the reference simulation Fig. \ref{fig:Figure1}(b). In all cases, Ohmic heating is dominant in the front injection region of the target whilst drag heating becomes more important deeper into the target which is already reported by Davies\cite{davies2002wrong} and Santos et al.\cite{santos2017isochoric}. The reason for this similarity is that the focal spot size was modified to ensure all the simulations had the same on-target laser intensity. i.e. the same fast electron energy where is scaled as $\mathcal{E}_f \propto \sqrt{I_L \lambda_L^2}$ in ponderomotive regime. This removes the absorption coefficient from the laser absorption mechanism that drives the injected electron beam density and the energy flux balance equation, i.e. $\beta I_L = n_f v_f \mathcal{E}_f$.\\

Increasing the absorption coefficient from 5$\%$ to 30$\%$, which may arise through differences in laser contrast and the plasma scale length on the front laser-irradiated surface of a target \cite{gibbon2005short,kruer1986laser}, couples more energy to the target resulting in increased temperature Fig. \ref{fig:Figure5}(d)-(f).

\section{A model of Ohmic and drag heating}
\label{sec:analytic}

In this section, a model is provided to support the interpretation of the result presented in Sec \ref{sec:Sim_results}. To obtain this model, we assume that the electron beam is a monoenergetic and rigid beam, i.e. fast current density is fixed \cite{davies2003electric}, $j_f=e n_f v_f$, where $e$ is the electronic charge, $n_f$ is the fast electron number density and $v_f$ is the fast electron velocity, assumed to be the speed of light, $c$. We assume Spitzer-like resistivity, this occurs in the majority of materials when the target temperature exceeds tens of eV \cite{bell2003resistive,davies2003electric}. In addition, a complete ionization is assumed such as $n_e = Z^*n_i$, with $Z=Z^*$. The time-integrated internal energy density due to this heating is,
\begin{equation}
{U_{\Omega}}= \frac{3}{2} Z^* n_i k_B T_e
\label{eq:UOhmic}
\end{equation}
where $Z^*$ is the ionization and $n_i$ is the ion number density, $k_B$ is Boltzmann constant and $T_e$ is the background electron temperature in eV. The background temperature is given as\cite{robinson2013rapid, glinsky1995regimes}, 
\begin{equation}
T_e= [T_o^{5/2}+B~t_h]^{2/5}
\label{eq:temp}
\end{equation}
where $T_o$ is the initial target electron temperature in eV. The time of heating $t_h$ often taken as the laser pulse length and $B=(5Z \log \Lambda j_f^2)/(3en_e)$, where $\log \Lambda$ is the Coulomb logarithm. In a resistively heated target $T_e >> T_o$ which allows the following approximation to Eq. (\ref{eq:UOhmic}), 
\begin{equation}
{U_{\Omega}} \approx n_e^{3/5} Z^{*2/5} n_f^{4/5} t_h^{2/5}
\label{eq:UOhmhicapprox}
\end{equation} 

The time-integrated internal energy density due to drag heating can be obtained by multiplying fast electron density, $n_f$, with the average energy loss per unit length due to fast electron collisions with the background electrons, $f_{drag}$\cite{bethe1930theorie,bethe1932bremsformel}, 
\begin{equation}
{U}_{drag} \approx f_{drag} n_f v_f t_h
\label{eq:drag}
\end{equation}
\begin{equation}
f_{drag} =  \frac{e^4 n_e L_d}{4 \pi  \epsilon^2_0 m_e v^2_f} 
\label{eq:fdrag}
\end{equation}\\
where $\epsilon_o$ is permittivity of free space, $m_e$ the electron mass and $L_d$ is a dimensionless quantity that is known as the drag stopping number for fast electrons \cite{ robinson2014theory},
\begin{equation}
L_{d} =  \ln \frac{pv_f}{\sqrt{\gamma+1} \hbar \omega_p} - \frac{\ln 2}{2} + \frac{9}{19} + \frac{(1/2) \ln2+1/16}{\gamma^2} - \frac{\ln 2+1/8}{\gamma}
\label{eq:Ldrag}
\end{equation}\\
where $p$ is the fast electron momentum, $\gamma$ is the relativistic Lorentz factor, $\hbar$ is the reduced Planck constant and $\omega_p$ is the electron plasma frequency. The drag expression in Eq.(\ref{eq:fdrag}) is valid for fast electrons with energies from 10 keV to a few MeV \cite{davies1997short}.
The drag stopping number, Eq.(\ref{eq:Ldrag}), characterizes the logarithmic dependence of collisional stopping of fast electrons in plasma. Notice that $L_d$ differs from stopping range that is obtained by integrating the energy loss along the electron trajectory\cite{ robinson2014theory}.

Dividing Eq.(\ref{eq:UOhmhicapprox}) by Eq.(\ref{eq:drag}) provides as approximation expression of the time-integrated ratio for depositing energy from fast electrons into a plasma via Ohmic and drag heating,
\begin{equation}
\frac{{U}_{drag}}{{U}_{\Omega}} \approx n_i^{2/5}~ n_f^{1/5}~t_h^{3/5}~L_d
\label{eq:ratio}
\end{equation}

Equation (\ref{eq:ratio}) illustrates the main parameters controlling the competition between Ohmic and drag heating mechanisms are; target or material density and the heating time. This expression suggests that 1) drag heating will dominant at high densities, e.g. in compressed plasmas, 2) Ohmic heating will govern in low density plasmas, for example ablation plasma and possibly foams, 3) drag heating becomes the leading mechanism when using long duration, picosecond, laser pulses whilst Ohmic heating is more important for short, sub-picosecond, laser pulses. Equation (\ref{eq:ratio}) also suggests a weaker dependence on the fast electron density. This expression supports the outcomes of our numerical study outlined in Sections \ref{sec:Sim_results} (A) and \ref{sec:Sim_results} (B). \\

For Section \ref{sec:Sim_results} (C), Eq.(\ref{eq:ratio}) is derived under assumption that the fast electron velocity is nearly the speed of light. This is valid when these electrons are generated via relativistic intensities. In case of sub-relativistic intensity, the fast electrons would have about 55$\%$ speed of light when the fast electron energy, for example, is about 100 keV. Including this into Eq.(\ref{eq:fdrag}) via the energy flux balance, i.e. $n_f \propto 1/(0.55 v_f)$, would rise the drag heating over Ohmic heating by factor of 3. This explains the results of Fig.\ref{fig:Figure3}(a) as drag heating exceeds Ohmic heating nearly everywhere in the target. This is inline with Davies et al. \cite{davies1997short}. In addition, to understand the difference in simulation results between sub-relativistic and relativistic intensities, Eq.(\ref{eq:ratio}) needs to be written as function of laser intensity. If one considers the balance in the energy flux, for sub-relativistic intensity where $\mathcal{E}_f \propto I_L^{1/3}$ and $v_f \propto \mathcal{E}^{1/2}$, the ratio of Eq.(\ref{eq:ratio}) would be ${{U}_{drag}}/{{U}_{\Omega}} \approx I_L^{-1/15}$. This implies that the ratio of drag heating to Ohmic heating decreases as laser intensity increases and Ohmic heating would be more important at higher laser intensities. For relativistic intensity where $\mathcal{E}_f \propto I_L^{1/2}$, the ratio is ${{U}_{drag}}/{{U}_{\Omega}} \approx I_L^{1/10}$.Both results agree with Figures \ref{fig:Figure3}(b) and (c) as Ohmic heating strengthens with the increase in laser intensity. \\


The atomic number Z does not appear in Eq. (\ref{eq:ratio}). This is inline with our observation in Sec. \ref{sec:Sim_results} (D) that $Z$ has negligible role on the competition under these conditions considered here.

For Section \ref{sec:Sim_results} (E), substituting $\beta$ from the energy flux balance equation into Eq. (\ref{eq:ratio}) suggests ${{U}_{drag}}/{{U}_{\Omega}} \approx \beta^{1/5}$. This indicates  the absorption coefficient has a relatively small influence on the competition between Ohmic and drag heating which is again supported by the simulations.\\  

\section{Discussion and Conclusion}
\label{sec:conclusion}

In this paper, we have numerically studied the relative importance of Ohmic and drag heating in fast electron heated plasmas using sub- and few-ps laser pulses that span intensities of 10$^{17}$ to 10$^{20}$ W/cm$^{2}$. The three-dimensional hybrid-PIC simulations indicates that there are three scenarios in the target heating via fast electrons; Ohmic heating is the leading mechanism in lower density targets, drag heat is dominant at densities above solid density, and that there is an intricate interplay of both Ohmic and drag heating at solid density. Experiments commonly use solid density targets where Ohmic heating is the leading heating mechanism at the front of the target. This region is dominated by strong temperature gradients, rising rapidly to high temperatures followed by a significant fall with 10's$~\mathrm{\mu m}$ depth. Beyond this region there is an extended region of modest temperature where the gradients are much shallower. Energy deposition due to drag heating is more consistent along the length of a target, and where drag heating dominates the temperature gradients are shallower.  The use of longer laser pulses will promote drag heating leading to regions, beyond the laser interaction region, that are more uniformly heated. The use of short, sub-ps, pulses will lead to a dominance of Ohmic heating and a target with strong temperature gradients.\\ 

The laser intensity is important, and using sub-relativistic intensities can further enhance drag heating. Fast electron heating experiments have typically used intensities exceeding $I_L \approx 10^{18}$ W/cm$^{2}$ where simulations indicated Ohmic and drag heating are equally important. At $I_L \geq 10^{19}$ W/cm$^{2}$ Ohmic heating is dominant and strong temperature gradients arise.  An important consideration is the spatio-temporal variation in laser intensity, and hence fast electron energy, across a focal spot and the pulse shape. These variations lead to a yet more complex situation requiring simulations to understanding which heating mechanism regulates the target temperature.\\

The simulations suggest atomic number and ionization do not influence the relative importance of Ohmic and drag heating, whereas maximizing the laser absorption, e.g. via a pre-plasma, is essential to achieving the highest background temperatures but does not influence the competition between the Ohmic and drag heating mechanisms.\\

The model, represented by Eq. (\ref{eq:ratio}), enables a straightforward interpretation of the simulation results. The model links the main physical parameters controlling these heating mechanisms; these are target ion number density, the duration of the laser pulse. There is a weaker dependence upon the fast electron number density. The drag stopping number directly influences drag heating yet the logarithmic dependence is in a slow variation \cite{robinson2014theory} compared with the others variables in the model.\\ 

This study was performed under conditions where the target heating is `ideal'; a target with perfectly reflective boundaries, the divergence angle is controlled, the laser focal spot is comparable to target transverse directions. The assumption of rigid beam ensures effects such as filamentation and fast electron current hollowing do not develop \cite{davies2003electric}. The Lee–More resistivity is employed in ZEPHYROS \cite{robinson2014theory} to capture the low-temperature, partially ionized stage of the target which this model does not consider. It should be noted that the present results are based on parametric study as shown in Table \ref{table:table1}. We refer the reader to Garland et al. \cite{ garland2016analysis} where the effect of low-temperature resistivity on Ohmic heating under realistic material conditions is discussed.\\

In summary, fast electron heating of solid density targets is possible but with gradients in temperature. These gradients are unavoidable yet can be reduced by limiting transport instabilities through target design, using longer laser pulse lengths and less energetic fast electron beams. This work would help researchers to design their experiment to approach the desirable electron temperature.

 \section{Acknowledgments}
The authors are grateful for the use of computing resources provided by STFC's Scientific Computing Department. This research was part supported by the EPSRC and First Light Fusion under the AMPLIFI Partnership EP/X025373/1. 

\section{DATA AVAILABILITY}
The data that support the findings of this study are available from
the corresponding author upon reasonable request.

\section{AUTHOR DECLARATIONS}
The authors have no conflicts to disclose.

\bibliographystyle{apsrev}
\bibliography{ref}

@article{sawada2024spatiotemporal,
  title={Spatiotemporal dynamics of fast electron heating in solid-density matter via XFEL},
  author={Sawada, H and Yabuuchi, T and Higashi, N and Iwasaki, T and Kawasaki, K and Maeda, Y and Izumi, T and Nakagawa, Y and Shigemori, K and Sakawa, Y and others},
  journal={Nat. Commun},
  volume={15},
  number={1},
  pages={7528},
  year={2024},
  publisher={Nature Publishing Group UK London}
}

@article{workman1995control,
  title={Control of bright picosecond X-ray emission from intense subpicosecond laser-plasma interactions},
  author={Workman, J and Maksimchuk, Anatoly and Liu, X and Ellenberger, U and Coe, JS and Chien, C-Y and Umstadter, D},
  journal={Phys. Rev. Lett.},
  volume={75},
  number={12},
  pages={2324},
  year={1995},
  publisher={APS}
}

@article{booth2015laboratory,
  title={Laboratory measurements of resistivity in warm dense plasmas relevant to the microphysics of brown dwarfs},
  author={Booth, N and Robinson, APL and Hakel, Peter and Clarke, RJ and Dance, RJ and Doria, D and Gizzi, LA and Gregori, G and Koester, P and Labate, L and others},
  journal={Nat. Commun},
  volume={6},
  number={1},
  pages={8742},
  year={2015},
  publisher={Nature Publishing Group UK London}
}

@article{key2006study,
  title={Study of electron and proton isochoric heating for fast ignition},
  author={Key, MH and Akli, K and Beg, F and Chen, MH and Chung, H-K and Freeman, RR and Foord, ME and Green, JS and Gu, P and Gregori, G and others},
  journal={J. Phys. IV (Proceedings)},
  volume={133},
  pages={371--378},
  year={2006}
}

@article{betti2016inertial,
  title={Inertial-confinement fusion with lasers},
  author={Betti, R and Hurricane, OA},
  journal={Nat. Phys.},
  volume={12},
  number={5},
  pages={435--448},
  year={2016},
  publisher={Nature Publishing Group UK London}
}

@article{remington2006experimental,
  title={Experimental astrophysics with high power lasers and Z pinches},
  author={Remington, Bruce A and Drake, R Paul and Ryutov, Dmitri D},
  journal={Rev. Mod. Phys.},
  volume={78},
  number={3},
  pages={755--807},
  year={2006},
  publisher={APS}
}

@article{bulanov2015problems,
  title={On the problems of relativistic laboratory astrophysics and fundamental physics with super powerful lasers},
  author={Bulanov, SV and Esirkepov, T Zh and Kando, M and Koga, J and Kondo, K and Korn, G},
  journal={Plasma Phys. Rep.},
  volume={41},
  number={1},
  pages={1--51},
  year={2015},
  publisher={Springer}
}

@article{gus2022resistivity,
  title={Resistivity contribution to stopping power and plasma heating by laser-accelerated electrons},
  author={Gus' kov, S Yu and Kuchugov, PA},
  journal={Phys. Plasmas},
  volume={29},
  number={12},
  year={2022},
  publisher={AIP Publishing}
}

@article{norreys2014fast,
  title={Fast electron energy transport in solid density and compressed plasma},
  author={Norreys, P and Batani, D and Baton, S and Beg, F N and Kodama, R and Nilson, PM and Patel, P and P{\'e}rez, F and Santos, JJ and Scott, RHH and others},
  journal={Nucl. Fusion},
  volume={54},
  number={5},
  pages={054004},
  year={2014},
  publisher={IOP Publishing}
}

@article{robinson2014theory,
  title={Theory of fast electron transport for fast ignition},
  author={Robinson, APL and Strozzi, DJ and Davies, JR and Gremillet, L and Honrubia, JJ and Johzaki, T and Kingham, RJ and Sherlock, M and Solodov, AA},
  journal={Nucl. Fusion},
  volume={54},
  number={5},
  pages={054003},
  year={2014},
  publisher={IOP Publishing}
}

@article{bell1997fast,
  title={Fast-electron transport in high-intensity short-pulse laser-solid experiments},
  author={Bell, AR and Davies, JR and Guerin, S and Ruhl, H},
  journal={Plasma Phys. Control. Fusion},
  volume={39},
  number={5},
  pages={653},
  year={1997},
  publisher={IOP Publishing}
}

@article{green2008effect,
  title={Effect of laser intensity on fast-electron-beam divergence in solid-density plasmas},
  author={Green, JS and Ovchinnikov, VM and Evans, RG and Akli, KU and Azechi, H and Beg, FN and Bellei, C and Freeman, RR and Habara, H and Heathcote, R and others},
  journal={Phys. Rev. Lett.},
  volume={100},
  number={1},
  pages={015003},
  year={2008},
  publisher={APS}
}

@article{weibel1959spontaneously,
  title={Spontaneously growing transverse waves in a plasma due to an anisotropic velocity distribution},
  author={Weibel, Erich S},
  journal={Phys. Rev. Lett.},
  volume={2},
  number={3},
  pages={83},
  year={1959},
  publisher={APS}
}

@article{bret2005characterization,
  title={Characterization of the Initial Filamentation of a Relativistic Electron Beam<? format?> Passing through a Plasma},
  author={bret, A and Firpo, M-C and Deutsch, C},
  journal={Phys. Rev. Lett.},
  volume={94},
  number={11},
  pages={115002},
  year={2005},
  publisher={APS}
}

@article{robinson2013rapid,
  title={Rapid embedded wire heating via resistive guiding of laser-generated fast electrons as a hydrodynamic driver},
  author={Robinson, APL and Schmitz, H and Pasley, J},
  journal={Phys. Plasmas},
  volume={20},
  number={12},
  year={2013},
  publisher={AIP Publishing}
}

@article{bethe1932bremsformel,
  title={Bremsformel f{\"u}r elektronen relativistischer geschwindigkeit},
  author={Bethe, Hans},
  journal={Zeitschrift f{\"u}r Physik},
  volume={76},
  number={5},
  pages={293--299},
  year={1932},
  publisher={Springer}
}

@article{bethe1930theorie,
  title={Zur Theorie des Zeemaneffektes an den Salzen der seltenen Erden},
  author={Bethe, H},
  journal={Zeitschrift f{\"u}r Physik},
  volume={60},
  number={3},
  pages={218--233},
  year={1930},
  publisher={Springer}
}

@article{musgrave2015review,
  title={Review of laser diagnostics at the Vulcan laser facility},
  author={Musgrave, Ian and Galimberti, Marco and Boyle, Alexis and Hernandez-Gomez, Cristina and Kidd, Andrew and Parry, Bryn and Pepler, Dave and Winstone, Trevor and Collier, John},
  journal={High Power Laser Sci. Eng.},
  volume={3},
  pages={e26},
  year={2015},
  publisher={Cambridge University Press}
}

@article{beg1997study,
  title={A study of picosecond laser--solid interactions up to 1019 W cm- 2},
  author={Beg, FN and Bell, AR and Dangor, AE and Danson, CN and Fews, AP and Glinsky, ME and Hammel, BA and Lee, P and Norreys, PA and Tatarakis, Ma},
  journal={Phys. Plasmas},
  volume={4},
  number={2},
  pages={447--457},
  year={1997},
  publisher={American Institute of Physics}
}

@article{wilks1992absorption,
  title={Absorption of ultra-intense laser pulses},
  author={Wilks, SC and Kruer, WL and Tabak, M and Langdon, AB},
  journal={Phys. Rev. Lett.},
  volume={69},
  number={9},
  pages={1383},
  year={1992},
  publisher={APS}
}

@article{lee1984electron,
  title={An electron conductivity model for dense plasmas},
  author={Lee, Yim T and More, RM},
  journal={Phys. Fluids},
  volume={27},
  number={5},
  pages={1273--1286},
  year={1984},
  publisher={AIP Publishing}
}

@article{thomas1927calculation,
  title={The calculation of atomic fields},
  author={Thomas, Llewellyn H},
  journal={Math. Proc. Camb. Philos. Soc.},
  volume={23},
  number={5},
  pages={542--548},
  year={1927},
  organization={Cambridge University Press}
}

@article{enrico1927metodo,
  title={Un Metodo Statistico per la Determinazione di alcune Prioprieta dell’Atomo},
  author={Enrico, Fermi},
  journal={Rend. Accad. Naz. Lincei},
  volume={6},
  pages={602--607},
  year={1927}
}

@book{gibbon2005short,
  title={Short pulse laser interactions with matter: an introduction},
  author={Gibbon, Paul},
  year={2005},
  publisher={World Scientific}
}

@book{kruer1986laser,
  title={Laser-plasma interactions},
  author={Kruer, William L},
  volume={3},
  year={1986}
}

@article{vauzour2012relativistic,
  title={Relativistic High-Current Electron-Beam Stopping-Power Characterization in Solids<? format?> and Plasmas: Collisional Versus Resistive Effects},
  author={Vauzour, B and Santos, JJ and Debayle, A and Hulin, S and Schlenvoigt, H-P and Vaisseau, X and Batani, D and Baton, SD and Honrubia, JJ and Nicola{\"\i}, Ph and others},
  journal={Phys. Rev. Lett.},
  volume={109},
  number={25},
  pages={255002},
  year={2012},
  publisher={APS}
}

@article{vaisseau2015enhanced,
  title={Enhanced relativistic-electron-beam energy loss in warm dense aluminum},
  author={Vaisseau, X and Debayle, A and Honrubia, JJ and Hulin, S and Morace, A and Nicola{\"\i}, Ph and Sawada, H and Vauzour, B and Batani, D and Beg, FN and others},
  journal={Phys. Rev. Lett.},
  volume={114},
  number={9},
  pages={095004},
  year={2015},
  publisher={APS}
}

@article{chawla2019effect,
  title={Effect of target material on relativistic electron beam transport},
  author={Chawla, S and Bailly-Grandvaux, M and McLean, HS and Patel, PK and Wei, MS and Beg, FN},
  journal={Phys. Plasmas},
  volume={26},
  number={3},
  year={2019},
  publisher={AIP Publishing}
}

@article{garland2016analysis,
  title={Analysis of the fast electron scaling theory for the heating of a solid target},
  author={Garland, RJ and Borghesi, M and Robinson, APL},
  journal={Phys. Plasmas},
  volume={23},
  number={8},
  year={2016},
  publisher={AIP Publishing}
}

@article{davies2003electric,
  title={Electric and magnetic field generation and target heating by laser-generated fast electrons},
  author={Davies, JR},
  journal={Phys. Rev. E},
  volume={68},
  number={5},
  pages={056404},
  year={2003},
  publisher={APS}
}

@article{davies1997short,
  title={Short-pulse high-intensity laser-generated fast electron transport into thick solid targets},
  author={Davies, JR and Bell, AR and Haines, MG and Gu{\'e}rin, SM},
  journal={Phys. Rev. E},
  volume={56},
  number={6},
  pages={7193},
  year={1997},
  publisher={APS}
}

@article{bell2003resistive,
  title={Resistive collimation of electron beams in laser-produced plasmas},
  author={Bell, AR and Kingham, RJ},
  journal={Phys. Rev. Lett.},
  volume={91},
  number={3},
  pages={035003},
  year={2003},
  publisher={APS}
}

@article{santos2017isochoric,
  title={Isochoric heating and strong blast wave formation driven by fast electrons in solid-density targets},
  author={Santos, JJ and Vauzour, B and Touati, M and Gremillet, L and Feugeas, JL and Ceccotti, T and Bouillaud, R and Deneuville, F and Floquet, V and Fourment, C and others},
  journal={New Journal of Physics},
  volume={19},
  number={10},
  pages={103005},
  year={2017},
  publisher={IOP Publishing}
}

@article{volpe2013collisional,
  title={Collisional and collective effects in two dimensional model for fast-electron transport in refluxing regime},
  author={Volpe, L and Batani, D and Morace, A and Santos, JJ},
  journal={Physics of Plasmas},
  volume={20},
  number={1},
  year={2013},
  publisher={AIP Publishing}
}

@article{touati2014reduced,
  title={A reduced model for relativistic electron beam transport in solids and dense plasmas},
  author={Touati, Micha{\"e}l and Feugeas, JL and Nicola{\"\i}, Ph and Santos, JJ and Gremillet, L and Tikhonchuk, VT},
  journal={New Journal of Physics},
  volume={16},
  number={7},
  pages={073014},
  year={2014},
  publisher={IOP Publishing}
}

@article{vauzour2014unraveling,
  title={Unraveling resistive versus collisional contributions to relativistic electron beam stopping power in cold-solid and in warm-dense plasmas},
  author={Vauzour, B and Debayle, A and Vaisseau, X and Hulin, S and Schlenvoigt, H-P and Batani, D and Baton, SD and Honrubia, JJ and Nicolai, Ph and Beg, FN and others},
  journal={Physics of Plasmas},
  volume={21},
  number={3},
  year={2014},
  publisher={AIP Publishing}
}

@article{glinsky1995regimes,
  title={Regimes of suprathermal electron transport},
  author={Glinsky, Michael E},
  journal={Physics of Plasmas},
  volume={2},
  number={7},
  pages={2796--2806},
  year={1995},
  publisher={American Institute of Physics}
}

@article{davies2002wrong,
  title={How wrong is collisional Monte Carlo modeling of fast electron transport in high-intensity laser-solid interactions?},
  author={Davies, JR},
  journal={Physical Review E},
  volume={65},
  number={2},
  pages={026407},
  year={2002},
  publisher={APS}
}
\end{document}